\documentclass[journal]{IEEEtran}

\usepackage{url}

\usepackage{graphicx}
\usepackage{amssymb}
\usepackage{amsmath}
\usepackage{bm}
\usepackage{multirow}
\usepackage{booktabs}

\begin{document}

\title{Guided Speaker Embedding Based Multiparty VAP}

\author{Hien Ohnaka, Koichiro Yoshino
\thanks{A part of this research was conducted by AIST and sub-contract entity, The University of Osaka, under FRONTia, a Japanese national program led by the Ministry of Economy, Trade and Industry of Japan (METI) and the New Energy and Industrial Technology Development Organization (NEDO), aimed at developing a domestic multimodal foundation model for AI robots and physical AI.}
\thanks{Hien Ohnaka is with the University of Osaka, Toyonaka, Osaka, 560-8531, Japan (e-mail: h.ohnaka@dis.sys.cs.osaka-u.ac.jp).}
\thanks{Koichiro Yoshino is with the University of Osaka, Toyonaka, Osaka, 560-8531, Japan (e-mail: yoshino.koichiro.es@osaka-u.ac.jp).}}

\maketitle

\begin{abstract}
Turn-taking prediction in multi-party conversations is important for spoken dialogue systems operating in the wild.
A previous method, Multimodal Multiparty Voice Activity Projection (MuVAP), can predict turn-taking events for conversations with any number of speakers using single-channel mixture speech and face embeddings.
However, because it relies only on face embeddings to identify speakers, 
its performance drops sharply when faces become invisible due to occlusion or movement outside the camera frame.
We propose Guided Speaker Embedding-based MuVAP (gMuVAP), which uses each speaker's profile extracted from the mixture as an additional identifier alongside face embeddings.
The proposed method iteratively updates these speaker profiles using its own predicted voice activity for each speaker as a guide.
Furthermore, we introduce identifier dropout, which randomly drops face embeddings and speaker profiles during training to improve robustness when one of the identifiers is missing.
Experiments show that gMuVAP maintains performance comparable to MuVAP when faces are visible, while achieving higher accuracy when visual information is missing.
Our source code is available at \url{https://github.com/OU-sigma-dis/gmuvap}.
\end{abstract}

\begin{IEEEkeywords}
multiparty dialogue, speaker embedding, spoken dialogue systems, turn-taking, voice activity projection
\end{IEEEkeywords}

\section{Introduction}
\IEEEPARstart{T}{urn-taking} is essential for achieving smooth interaction in spoken dialogue systems, 
where timely responses~\cite{timing_social_connection,timing_subjective_eval} and natural backchannels~\cite{backchannel_functions} play a critical role~\cite{turn_taking_survey}.
With recent advances in two-party turn-taking modeling, including end-to-end full-duplex dialogue models~\cite{moshi,j-moshi} and fast turn-taking models~\cite{vap,multilingual_vap}, there is growing interest in extending these approaches to multi-party dialogue, as many real-world conversations involve more than two participants.

To build dialogue systems and robots capable of adapting to diverse situations, multi-party turn-taking models have been proposed, as summarized in Table~\ref{tab:comparison}.
Early studies predicted the next speaker in multi-party meetings from non-verbal cues such as gaze~\cite{initial_multiparty_tracking}.
More recently, Triadic Voice Activity Projection (VAP)~\cite{triadic_vap} predicts turn-taking in three-party conversations using multi-channel inputs.
However, due to the architecture and constraints of dialogue systems, it is not always possible to assign a separate audio channel to each speaker.
Furthermore, its generalizability is limited because the number of output classes grows combinatorially with the number of speakers.
Multimodal Multiparty VAP (MuVAP), which operates on monaural audio, has been proposed as a robust approach to these challenges~\cite{muvap}.
This method uses face embeddings derived from Active Speaker Detection (ASD)~\cite{talknet} as identifiers for each speaker, 
enabling multi-party turn-taking prediction independent of the number of speakers.

However, MuVAP relies solely on face embeddings to identify speakers, causing performance to drop when participants move out of the camera frame or face detection fails.
To address this, we propose Guided Speaker Embedding-based MuVAP (gMuVAP), a more robust multi-party turn-taking model.
Guided Speaker Embedding~\cite{guided_speaker_embedding,guided_speaker_embedding2} is an approach that extracts speaker embeddings preserving only the target speaker's features from a monaural mixture, 
conditioned on the voice activity labels of the target and non-target speakers.
By combining these audio-based speaker embeddings with face embeddings as identifiers for each speaker, our model is expected to operate robustly even when visual information is missing.
We also introduce identifier dropout to prevent the model from relying solely on either type of embedding.
Furthermore, we introduce a Voice Activity Detection (VAD) loss and investigate a method for updating the speaker profiles using the model's own voice-activity predictions during inference.
Experiments on the AMI Corpus~\cite{amicorpus} show that gMuVAP achieves performance comparable to MuVAP when visual information is available, and operates more robustly than MuVAP when visual information is missing.

\begin{table}[t]
\caption{Comparison with prior multiparty turn-taking models.}
\vspace{-2mm}
\label{tab:comparison}
\centering
\footnotesize
\setlength{\tabcolsep}{2.5pt}
\begin{tabular}{lcccc}
\hline \hline
Method & Mixture & Variable & Visual & Acoustic \\
 & input & \# spk. & spk. emb. & spk. emb. \\
\hline
Triadic VAP~\cite{triadic_vap} & $\times$ & $\times$ & - & - \\
+ Source Separation~\cite{skim,resepformer} & $\checkmark$ & $\times$ & - & - \\
MuVAP~\cite{muvap} & $\checkmark$ & $\checkmark$ & $\checkmark$ & $\times$ \\
\textbf{gMuVAP (Proposed)} & $\pmb{\checkmark}$ & $\pmb{\checkmark}$ & $\pmb{\checkmark}$ & $\pmb{\checkmark}$ \\
\hline \hline
\end{tabular}
\vspace{-4mm}
\end{table}

\section{Preliminary Formulation}
\begin{figure*}[t]
\centering
  \includegraphics[width=\linewidth]{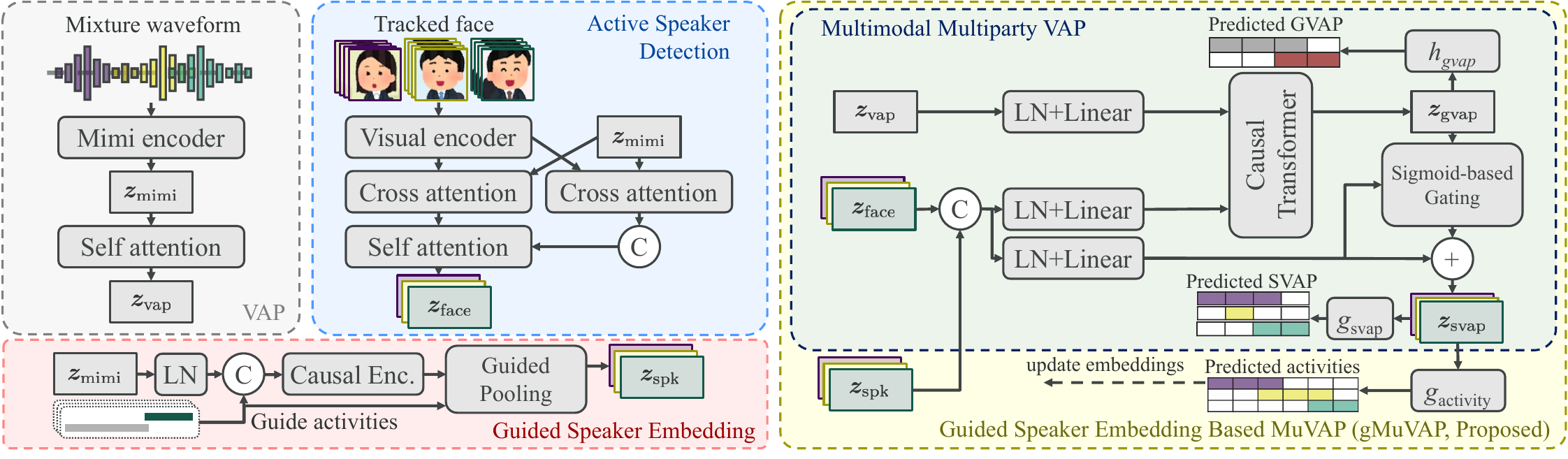}
  \vspace{-8mm}
  \caption{
    Overview of the proposed method and its constituent modules.
    Here, `C' denotes the concatenation operation and `LN' denotes layer normalization~\cite{layernorm}.
}
  \label{fig:architecture}
\vspace{-4mm}
\end{figure*}

We formulate multi-party turn-taking based on MuVAP~\cite{muvap}.
We consider features $X \in \mathbb{R}^{T \times D}$ extracted from the mixture waveform of an $N$-party conversation using a causal speech encoder~\cite{moshi}, 
where $T$ is the number of time steps and $D$ is the feature dimension.
First, as shown in Fig.~\ref{fig:architecture}, we consider face embeddings based on Active Speaker Detection (ASD) to identify speakers.
We obtain a sequence of face images $\bm{F}^{(n)}_{1:T}$ corresponding to each speaker $n$ extracted by an external face detector~\cite{face_detect}, 
and apply a causal TalkNet-based~\cite{talknet} ASD model $g_\mathrm{asd}(\cdot)$ to obtain $\bm{z}^{(n)}_{\mathrm{face},t} = g_\mathrm{asd}(\bm{X}_{1:t},\, \bm{F}^{(n)}_{1:t})$, where $\bm{X}_{1:t}$ and $\bm{F}^{(n)}_{1:t}$ denote the frames up to time step $t$.
Furthermore, we extract conversational features $\bm{z}_{\mathrm{vap},t} = g_\mathrm{vap}(\bm{X}_{1:t})$ using a VAP model $g_\mathrm{vap}(\cdot)$ that predicts future voice activity from the mixture waveform.
These two types of features are used as inputs to MuVAP.

\noindent\textbf{Role-Relative Projection.}
A simple approach is to model the joint voice activity states of all $N$ speakers, but the number of states grows exponentially with $N$~\cite{triadic_vap}.
To address this problem, MuVAP assumes that important turn transitions occur between the current holder and the next holder.
Under this assumption, tracking turn states can be broken down into two sub-tasks:
(1) identifying the current and next holders, and
(2) determining what type of turn transition occurs between them.

Here, we assume that each participant speaks with their face visible for about $1$ second after joining the conversation, which is reasonable for typical meeting or robot-dialogue scenarios.
MuVAP first employs Speaker VAP (SVAP) to identify the current and next holders.
SVAP uses the speaker-specific features $\bm{z}^{(n)}_{\mathrm{face},t}$ together with global conversational features, which are obtained by passing $\bm{z}_{\mathrm{vap},t}$ and the face embeddings of all speakers through a causal transformer.
The global features are integrated into each speaker's features by sigmoid-based gating.
Using these features, SVAP discretizes the next $2$ seconds into $K=4$ bins and independently classifies whether each speaker $n$ is speaking in each bin $k$.
SVAP is trained with the binary cross-entropy loss $\mathcal{L}_\mathrm{svap}$ averaged over all speakers, time steps, and bins.

At each time step $t$, the current and next holders are determined as follows: 
The current holder is the speaker with the highest predicted probability for the nearest-future bin ($k=1$), averaged over the past $2$ seconds up to time step $t$.
The next holder is, among the speakers excluding the current holder, the one with the highest predicted amount of speech over the future $2$ seconds, determined by SVAP at time step $t$.

It then employs Global VAP (GVAP) to capture mutual turn transitions between the two identified holders.
GVAP predicts the joint speech state of the current and next holders from the past into the future.
Specifically, it discretizes the $2$-second windows before and after time step $t$ into bins, 
and represents the combination of their speech activities across these bins as one of $C$ discrete states.
GVAP is trained as a $C$-class classification model to predict this state with the cross-entropy loss $\mathcal{L}_\mathrm{gvap}$ averaged over time steps.
This allows pairwise turn transitions, such as turn holds and shifts, to be handled within the same framework as conventional two-party VAP~\cite{vap,multilingual_vap}.
Because the prediction target is restricted to the joint state of two holders, 
the number of states remains constant regardless of the number of speakers $N$, 
enabling the same model to be applied to conversations with any number of participants.
Note that during training, the conditions for the two holders are given based on ground-truth labels.

\section{Proposed Method}
In MuVAP, $\bm{z}^{(n)}_{\mathrm{face},t}$ is the only cue for identifying each speaker.
Therefore, if a speaker's face becomes invisible due to occlusion, movement, or detection errors, the cue for predicting their voice activity is lost, which can cause the entire turn-state tracking to fail.
To address this, we use speaker embeddings extracted from each speaker's voice as an additional identifier.
Conventional speaker embedding methods~\cite{ecapa_tdnn,campp} assume single-speaker input, so the quality of the resulting embeddings degrades when these methods are applied to mixed speech from multi-party conversations~\cite{guided_speaker_embedding}.
We therefore adopt guided speaker embedding~\cite{guided_speaker_embedding,guided_speaker_embedding2}, which uses the target speaker's voice activity as a guide to extract that speaker's features from the mixture even during overlapping speech.
Furthermore, while audio-based embeddings cannot be obtained until a speaker speaks at least once, 
face embeddings are available for visible speakers regardless of whether they are speaking.
Thus, the two modalities complement each other's limitations, and combining them enables multi-party turn-taking that is robust against missing visual information.

\subsection{Guided Speaker Embedding~\cite{guided_speaker_embedding2}} \label{sec:gse}
Guided speaker embedding~\cite{guided_speaker_embedding2} takes the target speaker's voice activity $\ell_\mathrm{tar} \in \{0,1\}^T$ and the non-target speakers' voice activity $\ell_\mathrm{n\text{-}tar} \in \{0,1\}^T$ as conditions.
The embedding is then obtained as follows:
\begin{align}
    \bm{v} = f(\bm{X},\ell_\mathrm{tar},\ell_\mathrm{n\text{-}tar}) \in \mathbb{R}^{T\times D}, \bm{z}_\mathrm{spk} = p(\bm{v},\ell_\mathrm{tar}) \in \mathbb{R}^{D}
\end{align}
where $f$ is an encoder that extracts frame-level features, and $p$ is a pooling mechanism that aggregates them into a single feature vector.
Unlike conventional speaker embeddings, this method can learn to select which frames to focus on and which frames to ignore based on voice activity.
As a result, it greatly reduces contamination of the speaker embedding by speech from non-target speakers.

\subsection{Guided Speaker Embedding Based MuVAP (gMuVAP)} \label{sec:gmuvap}
Our proposed method, gMuVAP, identifies each speaker using both face embeddings and speaker profiles.

\noindent\textbf{Speaker profile.}
For each speaker $n$, we compute a guided speaker embedding from the mixture based on Sec.~\ref{sec:gse}.
To enable streaming processing, 
we replace the pooling mechanism $p$ with a cumulative average over the target speaker's active segments up to time step $t$, 
iteratively updating each speaker's profile $\bm{z}^{(n)}_{\mathrm{spk},t}$ as the conversation progresses.
This profile remains undefined until speaker $n$ speaks at least once, during which time it is treated as an invalid input.
During training, the profile is constructed via teacher forcing~\cite{teacher_forcing}.

\noindent\textbf{Fusion with face embedding.}
In gMuVAP, the concatenation of the face embedding $\bm{z}^{(n)}_{\mathrm{face},t}$ and the speaker profile $\bm{z}^{(n)}_{\mathrm{spk},t}$ is used as the input for each speaker.
This allows a speaker who has spoken at least once to continue being identified by their speaker profile even when their face is not visible.
Conversely, a speaker who has not yet spoken can still be identified by their face embedding as long as they are within the camera's field of view.

\noindent\textbf{Self-guided profile update.}
During inference, the voice activity of each speaker is not available for guided speaker embeddings.
One approach is to estimate each speaker's voice activity using an external online diarization model~\cite{ls-eend,softformer}, 
but this introduces dependency on additional models and extra computational cost.
If the turn-taking model itself can estimate each speaker's voice activity with sufficient accuracy, we can build a self-contained single-model system without external dependencies, which is desirable in practice.
Therefore, we add a VAD head to gMuVAP to estimate whether each speaker is currently speaking, and train it with the binary cross-entropy loss $\mathcal{L}_\mathrm{vad}$ averaged over all speakers and time steps.
During inference, the model iteratively predicts the voice activity at time step $t$ using the speaker profile up to time step $t-1$, and then updates the profile using this prediction as a guide.
The final training loss is $\mathcal{L} = \mathcal{L}_\mathrm{gvap} + \mathcal{L}_\mathrm{svap} + \mathcal{L}_\mathrm{vad}$.

\subsection{Identifier Dropout for Robust Inference} \label{sec:profile_dropout}
In training data, all participants' faces are visible in most cases, and speaker profiles are also accumulated from the very beginning of the conversation.
Consequently, the model may learn to rely solely on one of the two identifiers to identify speakers, 
risking prediction failure when that identifier becomes missing during inference.
We introduce identifier dropout, which randomly drops each of the two types of identifiers during training, following modality dropout~\cite{modality_dropout1,modality_dropout2} used in audio-visual speech processing to cope with missing modalities.
To simulate occlusion, head turning, or movement outside the camera frame, face dropout drops the face embeddings of selected speakers either intermittently in short segments or over continuous long segments.
To simulate the early stage of a conversation before a speaker has spoken, speaker profile dropout invalidates the speaker profiles of selected speakers from the beginning of a training sample up to a random time step.
Through these mechanisms, the model is expected to operate robustly during inference even when visual information or speaker profiles are unavailable.

\section{Experimental Evaluation}
\subsection{Experimental Setup}
\noindent\textbf{Datasets.}
We used the development sets of VoxCeleb1\&2~\cite{voxceleb1,voxceleb2} to train the guided speaker embedding model.
We used the AMI Corpus~\cite{amicorpus} to train and evaluate the turn-taking model. 

\noindent\textbf{Models.}
We used Mimi~\cite{moshi,mimi_hf} as the speech encoder.
For VAP and ASD, we used the publicly available models from the official MuVAP~\cite{vap_mimi_hf,asd_mimi_hf}.
For the guided speaker embedding, we used a causal speaker encoder based on ReDimNet2~\cite{redimnet2,fastdiar} without temporal downsampling strides, trained via speaker classification with AAM-softmax~\cite{aam_softmax}.
All of these modules were frozen during the training of the turn-taking model.
For face dropout, in each training window, each speaker's face was dropped $10$ times in short segments of $0.2$--$1.0\text{ seconds}$ with a probability of $0.4$, and the faces of randomly selected speakers were dropped across the entire window with a probability of $0.6$.
Because preliminary experiments showed that adopting face dropout led to better performance, we also applied it to MuVAP as our baseline.
For gMuVAP, in addition to face dropout, we applied speaker profile dropout, which invalidated the speaker profiles of randomly selected speakers from the beginning of the training window up to a random time step with a probability of $0.3$.
All other settings follow our source code.

\noindent\textbf{Evaluation.}
For evaluation, we used the $15$ meetings in the AMI eval set.
We evaluated gMuVAP under two settings: 
\textbf{loop}, which iteratively updates the speaker profiles using the model's own predictions as a guide, 
and \textbf{oracle}, which uses the ground-truth voice activity as the guide, as if given by an ideal external diarization model.
Faces are dropped identically in both settings, and oracle serves as the topline of gMuVAP.
Based on the visibility assumption, we define $T_0$ for each meeting as the time step by which every speaker has accumulated $1$ second of speech, and allow the model to observe all participants' faces up to $T_0$.
To evaluate robustness to face loss after $T_0$, we dropped each speaker's face in contiguous spans placed at random positions, with their length determined by the drop ratio.
We varied the drop ratio from $0.0$ to $1.0$ in increments of $0.1$, averaging $5$ random seeds for $0.1$--$0.9$ and using a single trial for $0.0$ and $1.0$.

Following MuVAP~\cite{muvap}, evaluation events were extracted from segments where a single speaker speaks for $1\text{ second}$ before and after a gap; 
an event was labeled as a hold if the speakers before and after the gap were the same, 
and as a shift if they were different.
We used three metrics, each targeting a different aspect of turn-taking.
F1 evaluates the turn state, hold or shift, as the macro F1 score based on the shift probability from GVAP, whose output carries no speaker identity.
Cur. evaluates speaker identification at the decision point as the accuracy of identifying the speaker who was speaking immediately before it.
S/H evaluates speaker identification for the next turn as the accuracy of identifying the next speaker given the ground-truth hold/shift label, averaged over shifts (Shift, selecting the next holder) and holds (Hold, selecting the current holder).
For statistical significance testing, we used a permutation test~\cite{permutation_test} that swaps the outputs of two models at the meeting level.

\subsection{Results}
\begin{table}[t]
\caption{
    Overall results (\%).
    Bold denotes the best among methods without oracle. 
    $^{*}$ denotes a significant difference from MuVAP ($p<0.05$) in the $^{\dagger}$ conditions (others for analysis). 
}
\vspace{-2mm}
\label{tab:overall}
\centering
\scriptsize
\setlength{\tabcolsep}{2pt}
\begin{tabular}{lcccccc}
\hline \hline
 & \multicolumn{3}{c}{Drop 0.0$^{\dagger}$} & \multicolumn{3}{c}{Drop 0.5$^{\dagger}$} \\
\cmidrule(lr){2-4} \cmidrule(lr){5-7}
Method & F1 & Cur. & S/H (Shift/Hold) & F1 & Cur. & S/H (Shift/Hold) \\
\hline
MuVAP & 72.1 & 90.4 & 75.8 (62.3/89.3) & 71.7 & 72.6 & \textbf{64.0} (\textbf{53.1}/74.9) \\
gMuVAP (loop) & \textbf{73.7} & \textbf{91.5} & \textbf{76.6} (\textbf{62.6}/\textbf{90.6}) & \textbf{73.4} & \textbf{77.6} & 63.0 (49.0/\textbf{76.9}) \\
\hline
gMuVAP (oracle) & 73.3 & 95.3$^{*}$ & 80.9$^{*}$ (65.7/96.1$^{*}$) & 72.8 & 87.2$^{*}$ & 69.6 (51.3/87.9$^{*}$) \\
\hline
 & \multicolumn{3}{c}{Drop 1.0$^{\dagger}$} & \multicolumn{3}{c}{Before $T_0$ (161 events)$^{\dagger}$} \\
\cmidrule(lr){2-4} \cmidrule(lr){5-7}
Method & F1 & Cur. & S/H (Shift/Hold) & F1 & Cur. & S/H (Shift/Hold) \\
\hline
MuVAP & 71.7 & 26.3 & 31.3 (36.6/26.1) & \textbf{83.9} & 78.0 & \textbf{65.4} (\textbf{53.1}/77.6) \\
gMuVAP (loop) & \textbf{73.0} & \textbf{52.0}$^{*}$ & \textbf{46.6}$^{*}$ (\textbf{41.3}/\textbf{51.9}$^{*}$) & 77.9 & \textbf{84.2} & 59.1 (34.4/\textbf{83.8}) \\
\hline
gMuVAP (oracle) & 72.3 & 78.9$^{*}$ & 60.9$^{*}$ (41.1/80.7$^{*}$) & 73.7 & 87.6 & 66.0 (43.8/88.3) \\
\hline
 & \multicolumn{3}{c}{Seen (76 events)} & \multicolumn{3}{c}{Unseen (37 events)} \\
\cmidrule(lr){2-4} \cmidrule(lr){5-7}
Method & F1 & Cur. & S/H (Shift/Hold) & F1 & Cur. & S/H (Shift/Hold) \\
\hline
MuVAP & 66.4 & 75.0 & 76.4 (76.7/76.1) & 74.5 & \textbf{55.4} & \textbf{43.9} (\textbf{35.7}/\textbf{52.2}) \\
gMuVAP (loop) & \textbf{70.0} & \textbf{85.5} & \textbf{83.5} (\textbf{80.0}/\textbf{87.0}) & \textbf{82.2} & 48.6 & 37.4 (\textbf{35.7}/39.1) \\
\hline
gMuVAP (oracle) & 70.9 & 89.5 & 87.3 (83.3/91.3) & 82.2 & 89.2 & 77.8 (64.3/91.3) \\
\hline \hline
\end{tabular}
\vspace{-4mm}
\end{table}

\begin{figure}[t]
\centering
  \includegraphics[width=\linewidth]{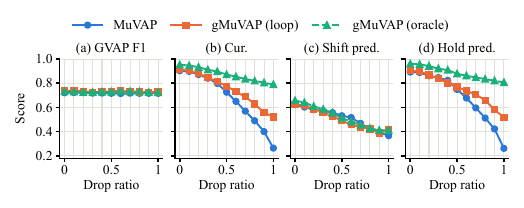}
  \vspace{-10mm}
  \caption{Performance of each method across different face drop ratios.}
  \label{fig:drop}
\end{figure}

\begin{table}[t]
\caption{
    Ablation of identifier dropout, pooled over drop ratios (\%). 
    Bold denotes the best in each block. 
    $^{*}$ denotes a significant difference from gMuVAP with both dropouts ($p<0.05$).
}
\label{tab:ablation}
\vspace{-2mm}
\centering
\footnotesize
\setlength{\tabcolsep}{2pt}
\begin{tabular}{lcccccc}
\hline \hline
Model & F1 & Cur. & S/H & Shift & Hold & VAD F1 \\
\hline
\multicolumn{7}{l}{\textit{Oracle}} \\
gMuVAP & \textbf{72.7} & \textbf{87.5} & \textbf{71.0} & 53.3 & \textbf{88.8} & - \\
\quad w/o face dropout & 72.0 & 77.0$^{*}$ & 65.8$^{*}$ & \textbf{53.5} & 78.2$^{*}$ & - \\
\quad w/o profile dropout & 70.5 & 84.7 & 68.4 & 53.3 & 83.5$^{*}$ & - \\
\quad w/o both & \textbf{72.7} & 74.6$^{*}$ & 62.9$^{*}$ & 51.1 & 74.7$^{*}$ & - \\
\hline
\multicolumn{7}{l}{\textit{Loop}} \\
gMuVAP & \textbf{72.7} & \textbf{74.7} & 63.2 & 51.3 & \textbf{75.1} & \textbf{74.1} \\
\quad w/o face dropout & 71.6 & 72.5 & \textbf{63.3} & 54.4 & 72.3 & 71.1 \\
\quad w/o profile dropout & 70.6 & 68.4$^{*}$ & 60.7 & \textbf{55.5}$^{*}$ & 66.0$^{*}$ & 68.9$^{*}$ \\
\quad w/o both & 71.9 & 68.6 & 60.3 & 52.5 & 68.1 & 69.0$^{*}$ \\
\hline \hline
\end{tabular}
\end{table}

\noindent\textbf{Trends by metrics.}
Table~\ref{tab:overall} and Fig.~\ref{fig:drop} show the overall results.
GVAP F1, which evaluates the turn state without speaker identity, showed no significant differences across most conditions.
Among the metrics that evaluate speaker identification, Shift prediction also showed no significant differences, likely because speaker embeddings offer little cue for who will speak next after a turn transition.
In contrast, gMuVAP achieved superior performance in Cur. and Hold, which identify the speaker who was speaking immediately before the decision point.
Thus, its primary benefit lies in identifying who is currently speaking.

\noindent\textbf{Results for each individual setting.}
At a drop ratio of $0.0$, gMuVAP in the loop setting achieved comparable performance to MuVAP across all metrics, 
demonstrating that no performance degradation occurs under normal conditions.
The oracle setting significantly outperformed MuVAP on the three metrics excluding F1, 
confirming the high potential of gMuVAP.
Under the severe condition of a drop ratio of $1.0$, 
the loop setting achieved significantly better performance even though it updated the speaker profiles using only its own predicted voice activity.
These results demonstrate the effectiveness of the proposed method when visual information is missing.

\noindent\textbf{Analysis of before $T_0$ and natural face dropping.}
We further evaluate performance prior to $T_{0}$ and during naturally missing visual information. 
Here, Seen denotes cases where a speaker's face was previously observed, 
whereas Unseen denotes cases where it was never observed. 
Before $T_{0}$, there were no significant differences between the models.
Note that Shift has only 16 events, precluding firm conclusions on this metric.
For naturally occurring missing visual information, gMuVAP performs very well under the Seen condition, demonstrating that it works effectively even for non-artificial occlusions.
In contrast, under the Unseen condition, the loop setting shows performance degradation compared to MuVAP.
When a speaker's face is never observed, the model under the loop setting has no cue to estimate their voice activity, preventing a speaker profile from being formed.
Our current model design cannot in principle handle such speakers whose face embeddings and speaker profiles are both unknown, leaving this issue for future work.
On the other hand, the strong performance of the oracle setting suggests that if an appropriate framework for forming speaker profiles can be realized, 
the model has the potential to operate effectively even under Unseen conditions.

\noindent\textbf{Ablation of identifier dropout.}
Table~\ref{tab:ablation} shows the ablation results for the two types of identifier dropout.
Here, VAD F1 is the frame-level F1 score of the voice activity predicted by the model itself in the loop setting against the ground truth, computed over all speakers after $T_0$.
Under the oracle setting, removing face dropout significantly degraded Cur., S/H, and Hold, whereas removing speaker profile dropout degraded only Hold.
In contrast, under the loop setting, removing speaker profile dropout significantly degraded Cur., Hold, and VAD F1, whereas removing face dropout caused no significant degradation.
However, only for Shift did removing speaker profile dropout yield significantly better results.
Because this effect is not observed under the oracle setting, it suggests that speaker profile dropout may make the model sensitive to VAD errors, leaving the improvement of VAD as future work.

The two types of dropout contribute differently.
Face dropout teaches the model to rely on speaker profiles when a face is missing, so it matters most under the oracle setting, where profiles are accurate.
Speaker profile dropout keeps predictions from failing when profiles are missing or incomplete, so it matters most under the loop setting, where profiles tend to be sparse.
Using both achieved the highest Cur. under both settings, confirming that the two are complementary.

\section{Conclusion}
We proposed gMuVAP, a multi-party turn-taking model based on guided speaker embeddings that is robust against missing visual information.
In future work, we plan to improve voice activity estimation and evaluate the model's operation in real-world conversational systems.

\bibliographystyle{IEEEtran}
\bibliography{ref}

\end{document}